\documentclass[11pt]{article}
\usepackage{amsmath,amssymb,color,comment,graphics,epsfig,cite}
\usepackage{amsfonts}
\usepackage{hyperref}
\usepackage{multirow}
\usepackage{booktabs}
\usepackage{amsmath}
\usepackage{subcaption}
\newcommand{\hoch}[1]{$\, ^{#1}$}
\newcommand{\be}{\bea}
\newcommand{\ee}{\eea}
\newcommand{\bea}{\setlength\arraycolsep{2pt} \begin{eqnarray}}
\newcommand{\eea}{\end{eqnarray}}
\newcommand{\nn}{\nonumber}

\def\a{\alpha}
\def\b{\beta}
\def\g{\gamma}

\def\d{\delta}

\def\e{\epsilon}

\def\k{\kappa}
\def\l{\lambda}

\def\r{\rho}
\def\s{\sigma}

\def\tl{\tilde{\ell}}
\def\hP{\hat{\Phi}}
\def\st{Schwarzschild--Tangherlini black hole}

\begin{document}
	\begin{center}

{\Large\bf{Exact Love Numbers of Reissner–Nordstr\"om Black Holes from Harrison Transformation}}

\vspace{20pt}
		
		{\large Minghao Xia\hoch{1} and Yi Pang\hoch{1,2}}
		
\vspace{10pt}
		
		{\it \hoch{1} Center for Joint Quantum Studies and Department of Physics,\\
			School of Science, Tianjin University, Tianjin 300350, China }
		\bigskip
		
		{\it \hoch{2}Peng Huanwu Center for Fundamental Theory,\\
			Hefei, Anhui 230026, China}
            
	\vspace{40pt}
		
		\underline{ABSTRACT}
	\end{center}
	\par

We investigate the static tidal response of higher-dimensional Reissner-Nordström black holes from a symmetry perspective. Timelike reduction of Einstein–Maxwell theory in the static, purely electric sector yields a nonlinear sigma model with an $SL(2,\mathbb{R})$ target-space symmetry, whose Harrison
transformation relates neutral and charged black hole solutions. By linearizing this transformation,
we construct exact tensor- and scalar-type perturbations of nonextremal Reissner-Nordström black holes from their Schwarzschild-Tangherlini counterparts, thereby obtaining closed-form expressions for the corresponding Love numbers. In particular, the scalar-type Love matrix, including the mixed gravitational and electromagnetic responses, is related to that of the neutral seed by a similarity transformation in an appropriately chosen perturbation basis and radial coordinate. This relation explains
the common pattern of vanishing Love numbers and the occurrence of logarithmic responses. Our
analytic results reproduce the known tensor-type Love numbers and exhibit excellent agreement with previous numerical results in the scalar sector.

\vfill{\footnotesize  xiaminghao@tju.edu.cn\ \ \ pangyi1@tju.edu.cn}

\thispagestyle{empty}
	\pagebreak
	
	\setcounter{tocdepth}{3} 
\tableofcontents 
	\newpage

\section{Introduction}

Tidal Love numbers characterize the conservative response of compact objects to external tidal fields
by relating their induced multipole moments to the applied tidal fields\cite{Binnington2009,Damour2009}. Since tidal effects are
imprinted on the gravitational waveforms of compact binaries\cite{Hinderer2010,Vines2011}, Love numbers provide important
observables for distinguishing different types of compact objects and testing theories of gravity\cite{Flanagan2008,Hinderer2008,Rodriguez2026,Chakraborty2026,Chakraborty2026a,Cardoso2019,Cardoso2019b}

In four-dimensional general relativity, the static Love numbers of Schwarzschild, Kerr, and Reissner--Nordstr\"om (RN) black holes all vanish\cite{Binnington2009,Charalambous2021,Chia2021,Cardoso2017,Rai2024}. Recently, this result has also been extended to Kerr--Newman black holes \cite{Ma2024, Chakraborty2026}. These remarkable results suggest that four-dimensional black holes behave like perfectly rigid objects under static tidal perturbations. However, non-vanishing Love numbers can arise in higher dimensions \cite{Kol2012,Hui2021,Cardoso2019,Deshpande2026}, in the presence of a cosmological constant\cite{Nair2024,Franzin2024}, for fermionic perturbations
\cite{Chakraborty2026c,Pang2026}, for electrically charged scalar perturbations of magnetically charged black holes\cite{Pereniguez2026}, in modified theories of gravity
\cite{Katagiri2024,Cano2025,Garcia-Saenz2025, Singha2026}, and for black holes surrounded by matter \cite{Cardoso2020,Cannizzaro2024}.

Kol and Smolkin first derived analytic expressions for the gravitoelectric Love numbers of higher-dimensional Schwarzschild black holes \cite{Kol2012}. Hui et al. subsequently extended the analysis to the full spectrum of massless spin-0, spin-1, and spin-2 fields \cite{Hui2021}. Their results reveal a nontrivial dependence of the Love numbers on the spacetime dimension $D$ and the multipole index $\ell$. These analytic results are closely related to the underlying hypergeometric structure of the static perturbation equations.  Imposing regularity at the
horizon selects the physical solution, from whose asymptotic growing and decaying modes the Love numbers can be extracted. The corresponding connection coefficients can be expressed in terms of Gamma functions.

For charged black holes, the analysis of tidal responses is considerably more involved owing to the coupling between gravitational and electromagnetic perturbations \cite{Moncriefodd1974,Moncriefeven1974}. Kodama and Ishibashi developed a gauge-invariant perturbation formalism for higher-dimensional charged black holes and derived the corresponding decoupled master equations \cite{Kodama2004}. Pere\~niguez and Cardoso investigated tensor- and vector-type perturbations of RN black holes and obtained analytic expressions for tensor-type Love numbers and special cases of the vector-type Love numbers \cite{Pereniguez2022}. In our previous work \cite{Xia2026}, we extended their analysis to the full spectrum of static Love numbers of RN black holes and found that the scalar-type Love numbers exhibit qualitative features similar to those of  Schwarzschild black holes. However, owing to the complexity of the scalar-type perturbation equations, our results in this sector were obtained only numerically. Analytic expressions are particularly valuable for elucidating the underlying properties of Love numbers and facilitating systematic comparisons with those of other compact objects.

For higher-dimensional Schwarzschild black holes, an important observation is that although the scalar-type perturbations are described by Heun equations, these equations can be related to hypergeometric equations via appropriate field redefinitions \cite{Hui2021}. For RN black holes, the additional coupling between gravitational and electromagnetic perturbations makes it considerably more difficult to identify such field redefinitions. An alternative approach is to relate the RN perturbations to the well-understood perturbations of Schwarzschild black holes, which motivates us to exploit solution-generating symmetries. Since our study focuses on static perturbations, we perform a dimensional reduction of Einstein–Maxwell theory along the time direction, yielding a coset model with an $SL(2,\mathbb{R})$ symmetry\cite{Kleihaus2009}. By virtue of the Harrison transformation \cite{Harrison1968}, we establish an exact map between the static perturbations of Schwarzschild–Tangherlini and RN black holes, thereby obtaining a hypergeometric representation of the RN perturbations and closed-form expressions for their Love numbers.

A particularly interesting consequence of our analysis is that, in an appropriately chosen perturbation basis and radial coordinate, the scalar-type Love matrices of neutral and charged black holes are related by a similarity transformation,
\be
\mathbf{L}_{\rm RN}
=M_\infty\mathbf{L}_0 M_\infty^{-1},
\ee
where $\mathbf{L}_0$ and $\mathbf{L}_{\rm RN}$ denote the scalar-type Love matrices of the neutral seed and the charged solution, and $M_\infty$ is determined by the asymptotic form of the linearized Harrison transformation. This relation not only allows us to obtain the Love matrix of RN black holes algebraically from that of their neutral counterparts, but also provides a symmetry-based explanation for why the pattern of vanishing Love numbers and the occurrence of logarithmic responses are insensitive to the electric charge of the black hole.

We emphasize that our dimensional reduction assumes a static, purely electric ansatz. Consequently,
vector-type perturbations involving field components excluded by this ansatz lie beyond the scope
of the present framework. Furthermore, the charging transformation employed here is restricted to nonextremal black hole backgrounds.

This paper is organized as follows. In Section 2, we review the Harrison transformation in Einstein–Maxwell theory and derive its linearized form acting on static perturbations. In Section 3, we present the harmonic decomposition of the metric and Maxwell perturbations and discuss the gauge choice compatible with the Harrison transformation. In Section 4, we apply the transformation to tensor-type perturbations and reproduce the known Love numbers of Reissner–Nordström black holes. In Section 5, we construct exact solutions for the coupled scalar-type perturbations, derive the analytic expressions for the corresponding Love matrix, and compare our results with previous numerical calculations. We conclude in Section 6 with a summary and discussion. The monopole sector of the static scalar-type perturbations is discussed in Appendix A.
\section{Harrison Transformation in Einstein--Maxwell Theory}

To construct static perturbations of charged black holes, we first review the Harrison transformation in the static sector of Einstein--Maxwell theory. This transformation arises from a target-space isometry of the effective theory obtained by dimensional reduction along the time direction and allows static charged solutions to be generated from neutral ones. Linearizing the Harrison transformation then provides a map between static perturbations of the neutral seed and those of the corresponding charged solution.

\subsection{Static reduction and charging symmetry}

We start from the Einstein--Maxwell action in $D$-dimensional spacetime
\be
S=\frac{1}{16\pi}\int d^D x\,\sqrt{-g}
\left(R-\frac14 F_{\mu\nu}F^{\mu\nu}\right),
\qquad F_{\mu\nu}=2\partial_{[\mu}A_{\nu]}\,,
\label{EMaction}
\ee
where Newton’s constant has been set to unity. The ansatz for static and purely electric solutions takes the form
\bea
ds^2=-V^2dt^2+V^{-2/n}\gamma_{ij}dx^i dx^j\,,
\qquad
A=\kappa\hat{\Phi}\,dt,
\qquad
\kappa=\sqrt{\frac{2(n+1)}{n}}\,,
\label{ansatz}
\eea
where we set $n=D-3$.
The fields $V$, $\hat{\Phi}$, and $\gamma_{ij}$ are independent of
time. The factor $V^{-2/n}$ puts the spatial metric $\gamma_{ij}$
in the Einstein frame. After dropping a total derivative and
suppressing the overall time integral, the reduced Lagrangian
density is
\bea
\mathcal{L}
=\sqrt{\gamma}\left[
R[\gamma]
-\frac{n+1}{n}\gamma^{ij}
\frac{\partial_i V\,\partial_j V
      -\partial_i\hat{\Phi}\,\partial_j\hat{\Phi}}{V^2}
\right]\,.
\label{L}
\eea
The normalization of $\hat{\Phi}$ is chosen so that the coefficients of the two scalar kinetic terms are equal in magnitude. Their opposite signs arise from the timelike reduction of the Maxwell field.

Equation \eqref{L} describes $(D-1)$-dimensional Riemannian gravity coupled to a sigma model whose target space is  $AdS_2$. Specifically, the scalar fields $\phi^a(x)=(V(x),\hat{\Phi}(x))$ define a map from the spatial manifold to the target space
\bea
d\Sigma^2=G_{ab}d\phi^ad\phi^b=\frac{dV^2-d\hat{\Phi}^2}{V^2}\,.
\eea
Introducing null coordinates $(u_+,\,u_-)$ 
\be
V=\frac{1}{2}(u_++u_-),\quad \hP=\frac{1}{2}(u_+-u_-)\,,
\ee
in terms of which 
\be
G_{ab}d\phi^ad\phi^b=\frac{4du_+du_-}{(u_++u_-)^2}\,,
\ee
which is precisely the metric of $AdS_2$, admitting an $SL(2,\mathbb{R})$ isometry acting on $(V,\hat{\Phi})$ while leaving $\gamma_{ij}$ fixed. Thus the target space metric is invariant under the transformation
\begin{equation}
u_+'=\frac{\a u_{+}+\b}{\g u_{+}+\d},
\qquad
u_-'=\frac{\a u_{-}-\b}{\d-\g u_-},
\qquad \a\d-\b\g=1\,,
\end{equation}
where $\a,\b,\g,\d$ are real constants. For asymptotically flat backgrounds, we normalize the time coordinate so that $V\to1$ at spatial infinity and fix the additive gauge constant in the electric potential by imposing $\hP\to0$, so that $u_{\pm,\infty}=1$. The $SL(2,\mathbb{R})$ transformation that preserves this asymptotic normalization takes the form
\bea
u'_+= \frac{u_++b}{1+bu_+},\quad u'_-= \frac{u_--b}{1-bu_-},\quad b\in(-1,1)\,.
\label{har}
\eea
Returning to $(V,\hP)$, we have
\bea
V'=\frac{1}{2}(u_+'+u_-'),\quad \hP'=\frac{1}{2}(u_+'-u_-'),
\eea
and hence
\bea
&&V'=\frac{1}{2}\frac{(u_++b)(1-bu_-)+(u_--b)(1+bu_+)}{(1+bu_+)(1-bu_-)}=\frac{(1-b^2)V}{1+2b\hP-b^2(V^2-\hP^2)},\cr
&&\hP'=\frac{1}{2}\frac{(u_++b)(1-bu_-)-(u_--b)(1+bu_+)}{(1+bu_+)(1-bu_-)}=\frac{(1+b^2)\hP+b(1-V^2+\hP^2)}{1+2b\hP-b^2(V^2-\hP^2)}.
\label{tran}
\eea
which is precisely the Harrison transformation \cite{Harrison1968} used to generate charged backgrounds from neutral ones (see \cite{Tomlinson2022, Kleihaus2009,Fairhurst2001,Abdolrahimi2014} for specific applications). 

\subsection{Charging the Schwarzschild--Tangherlini seed}

We take the Schwarzschild--Tangherlini solution
\cite{Tangherlini1963} as the neutral seed. Denoting its areal
radius by $\rho$ and its mass parameter by $m$, the fields entering the ansatz \eqref{ansatz} are given by 
\bea
\begin{aligned}
V_S^2= 1-\frac{m}{\rho^n},
\qquad\hat{\Phi}_S = 0,\qquad\gamma_{ij}^{(S)}dx^i dx^j= V_S^{2/n}\left(\frac{d\rho^2}{V_S^2}+\rho^2 d\Omega_{D-2}^2\right)\,,
\end{aligned}
\eea
where $d\Omega_{D-2}^2$ is the metric on the unit $(D-2)$-sphere. The Harrison transformation preserves the reduced spatial metric,
while changing the conformal factor and electric field. Applying the Harrison transformation \eqref{tran} yields
\be
V_{\mathrm{RN}}
=\frac{(1-b^2)V_S}{1-b^2 V_S^2},
\qquad
\hat{\Phi}_{\mathrm{RN}}
=\frac{b(1-V_S^2)}{1-b^2 V_S^2},
\qquad
\gamma_{ij}^{(\mathrm{RN})}=\gamma_{ij}^{(S)}\,.
\label{harr}
\ee
 The angular part of the transformed metric therefore gives
\be
r^2:=V_{\mathrm{RN}}^{-2/n}V_S^{2/n}\rho^2\,.
\label{rrho}
\ee
It follows from Eq.~\eqref{harr} that
\be
r^n
=\rho^n\frac{V_S}{V_{\mathrm{RN}}}
=\rho^n\frac{1-b^2 V_S^2}{1-b^2}
=\rho^n+\Delta,
\qquad
\Delta\equiv\frac{b^2 m}{1-b^2}\,.
\label{torn}
\ee
Using $V_{\mathrm{RN}}/V_S=\rho^n/r^n$, we can now express the
transformed lapse in terms of $r$
\bea
V_{\mathrm{RN}}^2
=\frac{\rho^n(\rho^n-m)}{r^{2n}}
=\frac{(r^n-\Delta)(r^n-\Delta-m)}{r^{2n}}\,.
\eea
Comparison with the standard RN lapse identifies the parameters associated with the two horizons
\bea
r^n_-\equiv\Delta
=\frac{b^2 m}{1-b^2},
\qquad
r^n_+\equiv\Delta+m
=\frac{m}{1-b^2}\,.
\eea
In particular, the seed horizon $\rho^n=m$ maps to the outer horizon at $r=r_+$. The identification also implies $r^n=\rho^n+r^n_-,\, b^2=(r_-/r_+)^n$. To compare with our earlier work, we introduce the parameter $\sigma\equiv (r_-/r_+)^n=b^2$. Without loss of generality, we consider the nonnegative-charge branch in which $b=\sqrt{\sigma}$. The neutral limit is $\sigma=0$. To reconstruct the radial component of the metric, we differentiate Eq.~\eqref{torn} to obtain $dr=(\rho/r)^{n-1}d\rho$. The radial part of the transformed line element is then
\bea
V_{\mathrm{RN}}^{-2/n}V_S^{2/n}
\frac{d\rho^2}{V_S^2}
=\frac{dr^2}{V_{\mathrm{RN}}^2}\,.
\eea
The electric potential follows from Eq.~\eqref{harr} as
\bea
\hat{\Phi}_{\mathrm{RN}}
=\frac{\sqrt{\sigma}\,m}{(1-\sigma)r^n}
=\frac{\sqrt{(r_+r_-)^n}}{r^n}\,.
\eea
In summary, the transformed fields take the standard form of the higher-dimensional RN solution \cite{Kodama2004,Pereniguez2022},
\bea
ds^2
&=&-f(r)\,dt^2+\frac{dr^2}{f(r)}
  +r^2d\Omega_{D-2}^2,
\qquad
A=\psi(r)\,dt,
\qquad
\psi(r)=\frac{\kappa q}{r^n}\,,
\nn\\
f(r)
&=&\left(1-\frac{r^n_+}{r^n}\right)
  \left(1-\frac{r^n_-}{r^n}\right)
 =1-\frac{2\mu}{r^n}+\frac{q^2}{r^{2n}}\,,\nn
\eea
where $2\mu:=r^n_++r^n_-$ and
$q:=\sqrt{(r_+r_-)^n}$. At fixed $\mu$, the extremal limit corresponds to $\sigma\to1$. In the following, we restrict the construction to the nonextremal range $0\leq\sigma<1$.  

\subsection{Linearized map and its asymptotic limit}

At fixed $b=\sqrt{\sigma}$, the Jacobian matrix corresponding to Eq.~\eqref{tran} evaluated on the Schwarzschild--Tangherlini background ($\hP_S=0$) can be written as
\bea
J=\frac{\partial(V_S',\hP_S')}{\partial(V_S,\hP_S)}\bigg|_{\hP_S=0}
=\frac{1-\sigma}{(1-\sigma V_S^2)^2}
\begin{pmatrix}
1+\sigma V_S^2 & -2\sqrt{\sigma}\,V_S\\
-2\sqrt{\sigma}\,V_S & 1+\sigma V_S^2
\end{pmatrix}\,.
\label{Jacobian}
\eea
Consider perturbations around the Schwarzschild--Tangherlini background,
\bea
V=V_S+\e \d V_S,\quad \hP=0+\e \d \hP_S\,.
\eea
After substituting these expressions into Eq.~(\ref{tran}) and expanding $V'$ and $\hP'$ to first order in $\epsilon$, we obtain
\bea
&&V'=\frac{(1-\s)V_S}{1-\s V_S^2}+\e(1-\s)\frac{(1+\s V_S^2)\d V_S-2\sqrt{\s}V_S\d \hP_S}{(1-\s V_S^2)^2}+O(\e^2)\,,
\cr\cr
&&\hP'=\frac{\sqrt{\s}(1-V_S^2)}{1-\s V_S^2}+\e(1-\s)\frac{-2\sqrt{\s}V_S\d V_S+(1+\s V_S^2)\d \hP_S}{(1-\s V_S^2)^2}+O(\e^2)\,.
\eea
By definition, the perturbed RN fields take the form
\bea
V'=V_S'+\e \d V'+O(\e^2),\quad \hP'=\hP_S'+\e\d \hP'+O(\e^2)\,,
\eea
We thus obtain the linearized Harrison transformation for first-order perturbations,
\bea
\begin{pmatrix}\delta V'\\ \delta\hP'\end{pmatrix}=\frac{1-\sigma}{(1-\sigma V_S^2)^2}
\begin{pmatrix}
1+\sigma V_S^2 & -2\sqrt{\sigma}\,V_S\\
-2\sqrt{\sigma}\,V_S & 1+\sigma V_S^2
\end{pmatrix}\begin{pmatrix}\delta V_S\\ \delta\hP_S\end{pmatrix}\,.
\eea
In the static gauge, perturbations of the dimensionally reduced spatial metric obey
$\delta\gamma_{ij}^{(\mathrm{RN})}=\delta\gamma_{ij}^{(S)}$,
when both sides are expressed in the same spatial coordinates.
Nevertheless, in the $D$-dimensional metric, the perturbation of 
$V^{-2/n}$ contributes to that of the full spatial metric.

At spatial infinity ($V_S\to1$), the Jacobian matrix reduces to an SO(1,1) transformation
\bea
\begin{gathered}
J_\infty=\frac{1}{1-\sigma}\begin{pmatrix}1+\sigma&-2\sqrt\sigma\\-2\sqrt\sigma&1+\sigma\end{pmatrix}
=\begin{pmatrix}\cosh\eta&-\sinh\eta\\-\sinh\eta&\cosh\eta\end{pmatrix},
\end{gathered}\label{J}
\eea
where
\bea
\cosh\eta=\frac{1+\sigma}{1-\sigma},\quad \sinh\eta=\frac{2\sqrt\sigma}{1-\sigma}.
\eea

The Jacobian in Eq.~\eqref{Jacobian} determines
the charged perturbations throughout the black hole exterior, whose asymptotic behavior governs the leading-order mixing between gravitational and electric perturbations at spatial infinity. As we shall demonstrate, the latter is sufficient to determine the Love matrix of RN black hole from the tidal and response coefficients of the horizon-regular perturbations of the neutral seed.

\section{Mode expansion and gauge choice}
In this section, we discuss the gauge conditions imposed on perturbations of static black hole backgrounds described by the ansatz \eqref{ansatz}. Our gauge choice ensures that static tensor- and scalar-type
perturbations remain compatible with this ansatz, allowing the linearized Harrison transformation
to map perturbations of Schwarzschild–Tangherlini black holes to those of RN black holes. We also
establish the relation between our gauge choice and that adopted in \cite{Hui2021}.

\subsection{Quadratic Perturbation Action of Einstein--Maxwell Theory}
Starting from the $D$-dimensional Einstein–Maxwell action ~\eqref{EMaction}, we perturb
the metric field $g_{\mu\nu}$ and the gauge field $A_\mu$ around a background solution denoted as $(\bar g_{\mu\nu},\bar A_\mu)$
\be
 g_{\mu\nu}=\bar g_{\mu\nu}+\epsilon h_{\mu\nu},
 \qquad A_\mu=\bar A_\mu+\epsilon a_\mu\,.
 \label{expansion}
\ee
We use the background metric to raise and lower indices and define
\be
 h=\bar g^{\mu\nu}h_{\mu\nu},\qquad
 f_{\mu\nu}=2\bar\nabla_{[\mu}a_{\nu]},\qquad
 \bar F^2=\bar F_{\mu\nu}\bar F^{\mu\nu}\,.
\ee

Substituting Eq.~\eqref{expansion} into the action and performing integration by parts, we obtain the quadratic action for the perturbations at order $\epsilon^2$,
\be
 S^{(2)}=\frac{1}{16\pi}\int \mathrm{d}^D x\,
 (\mathcal L_a+\mathcal L_h+\mathcal L_m)\,,
\ee
in which the three  Lagrangian densities are
\bea
 &&\frac{\mathcal L_a}{\sqrt{-\bar g}} = -\frac14 f_{\mu\nu}f^{\mu\nu}\,,
 \cr
 &&\frac{\mathcal L_h}{\sqrt{-\bar g}}= -\frac14\bar\nabla_\lambda h_{\mu\nu}\bar\nabla^\lambda h^{\mu\nu}+\frac12\bar\nabla_\lambda h_{\mu\nu}\bar\nabla^\nu h^{\mu\lambda}\notag-\frac12\bar\nabla_\mu h\,\bar\nabla_\nu h^{\mu\nu}+\frac14\bar\nabla_\mu h\,\bar\nabla^\mu h\,,
 \cr
 &&\frac{\mathcal L_m}{\sqrt{-\bar g}}=f_{\mu\nu}\bar F^{\mu\lambda}h^\nu{}_{\lambda}-\frac14\bar F^{\mu\nu}\bar F^{\rho\sigma}h_{\mu\rho}h_{\nu\sigma}-\frac14 f_{\mu\nu}\bar F^{\mu\nu}h\notag-\frac{\bar F^2}{8(n+1)}h_{\mu\nu}h^{\mu\nu}+\frac{\bar F^2}{16(n+1)}h^2\,.
\eea
Following \cite{Hui2021}, we expand $h_{\mu\nu}$ and $a_\mu$ using harmonics on the unit $(n+1)$-sphere ($n=D-3$), with line element $\mathrm d\Omega_{n+1}^{2}=\Omega_{AB}\,\mathrm d\theta^{A}\mathrm d\theta^{B}$ and covariant derivative $\hat D_A$. The explicit component expansion is given by
\bea
a_t(t,r,\theta)
&=&a_t(t,r)Y_{\ell m}\,,
\cr
a_r(t,r,\theta)
&=&a_r(t,r)Y_{\ell m}\,,
\cr
a_A(t,r,\theta)
&=&a_L(t,r)\hat D_A Y_{\ell m}
  +a_T(t,r)Y_{A,\ell m}^{(T)}\,,
\cr
h_{tt}(t,r,\theta)
&=&f(r)H_0(t,r)Y_{\ell m}\,,
\cr
h_{tr}(t,r,\theta)
&=&H_1(t,r)Y_{\ell m}\,,
\cr
h_{rr}(t,r,\theta)
&=&f(r)^{-1}H_2(t,r)Y_{\ell m}\,,
\cr
h_{tA}(t,r,\theta)
&=&\mathcal H_0(t,r)\hat D_A Y_{\ell m}
  +h_0(t,r)Y_{A,\ell m}^{(T)}\,,
\cr
h_{rA}(t,r,\theta)
&=&\mathcal H_1(t,r)\hat D_A Y_{\ell m}
  +h_1(t,r)Y_{A,\ell m}^{(T)}\,,
\cr
h_{AB}(t,r,\theta)
&=&r^2\Bigl[
   K(t,r)\Omega_{AB}Y_{\ell m}
  +G(t,r)\hat D_{\{A}\hat D_{B\}}Y_{\ell m}\cr
&&
  +h_2(t,r)\hat D_{(A}Y_{B),\ell m}^{(T)}
  +h_T(t,r)Y_{AB,\ell m}^{(TT)}
  \Bigr]\,,
  \label{RW}
\eea
where summation over $\ell,m$ is omitted for notational simplicity. $Y_{\ell m}$ is a scalar harmonic on the unit $(n+1)$-sphere satisfying $-\hat D^2Y_{\ell m}=\lambda Y_{\ell m}$, with eigenvalue $\lambda=\ell(\ell+n)$. We denote the transverse vector harmonics by $Y_{A,\ell m}^{(T)}$ and the transverse-traceless tensor harmonics by $Y_{AB,\ell m}^{(TT)}$. Note that in the scalar sector, the amplitude $G$ multiplies the trace-free tensor harmonics $\hat D_{\{A}\hat D_{B\}}Y_{\ell m}$, which vanish for both $\ell=0$ and $\ell=1$. Therefore $G$ is absent in these modes, and the angular trace-free constraint Eq.~\eqref{G} applies only to $\ell\ge2$.

\subsection{Static Perturbation Variables in the Regge--Wheeler Gauge}
In this work, we focus on perturbations in the tensor and scalar sectors. The tensor sector is particularly simple, as it is described by a single
perturbation amplitude $h_T$. In contrast, for generic scalar-type multipoles, the scalar sector contains two physical degrees of freedom originating from the metric and Maxwell fields, which are generally coupled on a charged background. The remaining perturbation variables can be eliminated either by gauge fixing or by solving the constraint equations. As seen in Eq.~\eqref{RW}, for $\ell\ge2$, the scalar-type perturbations are described by 10 functions $H_0,H_1,H_2,K,G,\mathcal{H}_0,\mathcal{H}_1,a_t,a_r,a_L$. The three scalar-type diffeomorphism parameters and the $U(1)$ gauge parameter allow us to eliminate four of the ten perturbation variables. Specifically, the diffeomorphism and $U(1)$ gauge transformations are of the form
\bea
\delta h_{\mu\nu}
=\nabla_\mu \xi_\nu+\nabla_\nu \xi_\mu,\qquad 
\delta a_\mu
=(\mathcal L_\xi\bar A)_\mu+\partial_\mu\Lambda
=\xi^\nu\partial_\nu\bar A_\mu
 +\bar A_\nu\partial_\mu\xi^\nu+\partial_\mu\Lambda\,.
\label{gauge}
\eea   
In the static case, the time-independent scalar-type gauge parameters are of the form
\bea
\xi_{t}=f\xi_{0(\ell m)}Y_{\ell m},\qquad \xi_{r}=f^{-1}\xi_{1(\ell m)}Y_{\ell m},\qquad
\xi_{A}=\xi_{S(\ell m)}\hat D_A Y_{\ell m},\qquad \Lambda=\chi_{(\ell m)} Y_{\ell m}\,,
\label{gauge2}
\eea
where $\xi_0,\,\xi_1,\,\xi_S,\,\chi$ depend only on $r$. Here and below, we suppress the supercript $(\ell\,,m)$ carried by perturbations for simplicity. Under the gauge transformation Eq.~\eqref{gauge2}, the harmonic amplitudes transform as follows 
\bea
\begin{aligned}
\ell\ge0:\quad
&\delta H_0=-\frac{f'}{f}\xi_1, &
\delta H_1&=f\xi_0',\\
&\delta H_2=2\xi_1'-\frac{f'}{f}\xi_1, &
\delta K&=\frac{2\xi_1}{r}-\frac{2\lambda}{(n+1)r^2}\xi_S,\\
&\delta a_t=\psi'\xi_1, &
\delta a_r&=\chi'-\psi\xi_0',\\[2pt]
\ell\ge1:\quad
&\delta\mathcal H_0=f\xi_0, &
\delta\mathcal H_1&=f^{-1}\xi_1+\xi_S'-\frac{2\xi_S}{r},\\
&\delta a_L=\chi-\psi\xi_0, &&\\[2pt]
\ell\ge2:\quad
&\delta G=\frac{2\xi_S}{r^2}. &&
\end{aligned}
\label{shifts}
\eea
At $\ell\ge2$, the scalar-type gauge-invariant  perturbation variables can be chosen as
\begin{equation}
\begin{aligned}
\hat H_0&=H_0+f'X_r\,,
&\qquad \hat H_2&=H_2-2fX_r'-f'X_r\,,
\\
\hat K&=K-2fX_r/r+\lambda G/(n+1)\,,
&\qquad \hat a_t&=a_t-f\psi'X_r\,,
\end{aligned}
\label{inv}
\end{equation}
where $X_r:={\cal H}_1-\tfrac12 r^2G'$ transforms as $\delta X_r=f^{-1}\xi_1$.

To be compatible with the static ansatz Eq.~\eqref{ansatz}, 
we adopt the Regge--Wheeler (RW) gauge 
\be
\ell\ge1:\quad\mathcal{H}_0=\mathcal{H}_1=G=a_L=0\,,
\ee
where $G$ is identically absent for $\ell = 1$.
For $\ell\ge2$, this gauge sets $X_r = 0$, so the four gauge-invariant variables in Eq. \eqref{inv} coincide with $H_0$, $H_2$, $K$ and $a_t$.  At $\ell=0$, ${\cal H}_0,\,{\cal H}_1,\,G,\,a_L$ are already absent, and one can use $\xi_0,\,\chi$ to set $H_1=a_r=0$. When $\ell\ge1$, as we shall show in Eq.~\eqref{H1ar}, $H_1=a_r=0$ follow from the field equations. Thus, all the components of the perturbations outside the static ansatz are eliminated either by gauge fixing or by the field equations.  Consequently, the Harrison transformation can be employed as a solution-generating technique for static perturbations in the tensor and scalar sectors.  

We conclude this section by comparing the RW gauge (denoted by the superscript ${\rm RW}$) and the gauge of \cite{Hui2021} (denoted by the superscript ${\rm H}$)
which share $\mathcal H_0=G=a_L=0$ and differ only in their radial gauge
condition associated with $\xi_r$. A purely radial shift preserves these common conditions
and changes $K$ by $2\xi_1/r$. Starting from the RW gauge, a diffeomorphism generated by
$\xi_1=-rK^{\rm RW}/2$ brings the perturbations into the gauge of \cite{Hui2021}, in which  $K^{\rm H}=0$ and 
\begin{align}
H_0^{\rm H}&=H_0^{\rm RW}+\frac{rf'}{2f}K^{\rm RW}, &
H_2^{\rm H}&=H_2^{\rm RW}-(rK^{\rm RW})'+\frac{rf'}{2f}K^{\rm RW},\notag\\
\mathcal H_1^{\rm H}&=-\frac{rK^{\rm RW}}{2f}, &
a_t^{\rm H}&=a_t^{\rm RW}-\frac{r\psi'}{2}K^{\rm RW}\,.
\label{RWtoH}
\end{align}

\section{Tensor-Type Love Numbers of RN Black Holes}
In this section, we first obtain the horizon-regular solutions describing static tensor-type perturbations of
Schwarzschild–Tangherlini black holes in the RW gauge. Applying the Harrison transformation then yields the corresponding
perturbations of RN black holes. The calculation is conveniently performed in a common dimensionless radial
coordinate $x$ defined below Eq.~\eqref{tensorode}, in terms of which the tensor-type perturbations of the neutral and charged black holes are identical. Upon converting to the radial coordinate $z$ adopted in \cite{Xia2026}, we recover the known charge-dependent tensor-type Love
numbers.

\subsection{Tensor-Type perturbations of the Neutral Seed}
For $D>4$, substituting the harmonic expansion into the quadratic action and integrating over the sphere gives the two-dimensional effective action. In the RW gauge the effective Lagrangian density for the static tensor-type perturbations of Schwarzschild--Tangherlini black holes is
 \begin{align}
\frac{\mathcal L_T^{(2)}}{\rho^{n+1}}
={}&\frac12\Bigg[-\frac{f_S}{2}h_T'^2
+f_S\left(\frac{n}{\rho^2}
-\frac{2n+\lambda}{2f_S\rho^2}
+\frac{f_S'}{\rho f_S}\right)h_T^2\Bigg]\,.
\end{align} 
Here primes denote derivatives with respect to $\rho$ and $f_S=1-m/\rho^n$. Varying with respect to $h_T$  gives
\be
\rho^2 f_S h_T''
-\rho\left((n-1)f_S+\rho f_S'-2n\right)h_T'
-\lambda h_T=0\,.
\ee
 Introducing the effective multipole index $\tl=\ell/n$ and the dimensionless radial coordinate $x=(\rho^n-m)/m$, we obtain the hypergeometric equation
\bea
x(1+x)\partial_x^2h_T+(1+2x)\partial_x h_T
-\tl(\tl+1)h_T=0\,.
\label{tensorode}
\eea
The horizon is at $x=0$, while spatial infinity corresponds to $x\to\infty$. The radial coordinates of the Schwarzschild–Tangherlini and RN backgrounds are related by $\rho^n=r^n-r^n_-$, with $m=r^n_+-r^n_-$. Consequently, in terms of the RN radial coordinate $r$, we have $x=(r^n-r^n_+)/(r^n_+-r^n_-)$.
The horizon-regular solution normalized by $h_T(0)=1$ is given by 
\bea
h_T(x)={}_2F_1(\tl+1,-\tl;1;-x)\,.
\label{Hypht}
\eea

 The behavior of the solution at infinity depends on $\tilde\ell$:
\begin{enumerate}
  \item $2\tl+1\notin\mathbb Z$. The Gauss hypergeometric connection formula at infinity, given in Eq.~(15.8.2) of \cite{DLMF}, reads\footnote{The DLMF function is ${}_2F_1(-\tl,\tl+1;1;z)/\Gamma(1)$. Setting $z=-x$ gives $h_T(x)={}_2F_1(-\tl,\tl+1;1;-x)$.}
  \begin{align}
    {}_2F_1(a,b;c;-x)={}&\frac{\Gamma(c)\Gamma(b-a)}{\Gamma(b)\Gamma(c-a)}x^{-a}{}_2F_1\!\left(a,1+a-c;1+a-b;-\frac{1}{x}\right)\nonumber\\
    &+\frac{\Gamma(c)\Gamma(a-b)}{\Gamma(a)\Gamma(c-b)}x^{-b}{}_2F_1\!\left(b,1+b-c;1+b-a;-\frac{1}{x}\right)\,.
    \label{conn}
  \end{align}
  For the solution Eq.~\eqref{Hypht}, the
hypergeometric parameters are $(a,b,c)=(-\tl,\tl+1,1)$. Consequently, its large-x expansion is
\be
h_T(x)=x^{\tl}\bigl(T+O(x^{-1})\bigr)+x^{-\tl-1}\bigl(B+O(x^{-1})\bigr)\,,
\label{hT}
\ee
with $T=\Gamma(2\tl+1)/\Gamma(\tl+1)^2$ and $B=\Gamma(-2\tl-1)/\Gamma(-\tl)^2$. As $2\tl+1\notin\mathbb Z$, the two series have distinct powers. Thus the tensor Love number of the Schwarzschild--Tangherlini solution is given by
  \bea
  k_0=\frac{B}{T}=\frac{\Gamma(-2\tl-1)\Gamma(\tl+1)^2}{\Gamma(-\tl)^2\Gamma(2\tl+1)}\,.
  \label{k0}
  \eea
  
  \item For $2\tl+1\in\mathbb Z$, substituting the series ansatz $h_T(x)=x^{\tl}\sum_{j\ge0}a_jx^{-j}$ into Eq.~\eqref{tensorode} gives
  \bea
  j(2\tl+1-j)a_j=(\tl-j+1)^2a_{j-1},\qquad a_0=T.
  \eea
  When  $\tl$ is integer, the regular solution terminates at the constant term and has zero response. For half-integer $\tl$, the tidal
  series reaches the same power as the response term at $x^{-\tl-1}$ at $j=2\tl+1$. The solution therefore requires a logarithmic term, as in the standard series method for second-order equations~\cite{Kristensson2010}. Then the horizon-regular solution has the large-$x$ expansion
\be
h_T(x)=x^{\tl}\bigl[T+O(x^{-1})\bigr]
+x^{-\tl-1}\bigl[(B+O(x^{-1}))\log x+C+O(x^{-1})\bigr]\,.
\label{Slog}
\ee
  Here $B$ and $C$ denote the logarithmic and finite response coefficients, respectively. Unlike $C$, the
logarithmic coefficient $B$ is independent of the arbitrary scale entering the logarithm. In this case, the Love number is defined using $B$ and the hypergeometric expansion in Eq.~(15.8.8) of \cite{DLMF}\footnote{In Eq.~(15.8.8), $m=b-a=2\tl+1$. The $k=0$ term in the first sum gives the coefficient of $x^{\tl}$. In the second sum, the $\log(-z)$ part of the $k=0$ term gives the coefficient of $x^{-\tl-1}\log x$. Their ratio with the logarithmic coefficient in the numerator gives $R$.} gives
  \bea
  R=\frac BT
   =\frac{\tl^2}{2\tl+1}\frac{a_{2\tl}}{a_0}
   =\frac{\Gamma(\tl+1)^2}{\Gamma(-\tl)^2\Gamma(2\tl+1)\Gamma(2\tl+2)}\,,
  \label{R}
  \eea
\end{enumerate}

For $D>4$,  our tensor-type Love numbers agree with those obtained in \cite{Hui2021}, up to an overall normalization factor $r_s^{2\ell+n}$, where $r_s^n=m$. For noninteger values of $2\tl+1$, Eq.~\eqref{k0} reproduces Eq.
(4.26) of \cite{Hui2021}. For strictly half-integer $\tl$, the logarithmic response coefficients are related through
the asymptotic relation $\log(\rho_0/\rho)=-\log x/n+\mathrm{const}+O(x^{-1})$. Thus, the logarithmic Love number $-nR$ in \cite{Hui2021} corresponds to $R$ in our convention. In both conventions, the tensor-type Love numbers vanish for integer $\tl$.

\subsection{Tensor-Type Responses of RN Black Holes}

Since the Harrison transformation leaves the reduced spatial metric $\gamma_{AB}$ and its perturbation $\delta\gamma_{AB}$ invariant, using Eq.~\eqref{rrho} we have $h_T^{RN}(x)=h_T^S(x)$ in the same radial coordinate $x$. The RN tensor response therefore equals the seed response: $k_0$ for $2\tl+1\notin\mathbb Z$, zero for integer $\tl$, and $R$ for half-integer $\tl$.

For comparison with \cite{Xia2026}, we use the radial coordinate $z:=(r_+/r)^n=[1+(1-\sigma)x]^{-1}$ and define the tensor master field $\Psi_T:=r^{(n+1)/2}h_T/\sqrt{2}$. Since $x\sim\frac1{(1-\sigma)z}$ at large $x$, the conversion to $z$ gives
\be
k_T^{(z)}=(1-\sigma)^{2\tl+1}k_0,
\qquad
R^{(z)}=-(1-\sigma)^{2\tl+1}R\,.
\ee
The minus sign follows from  $\log x=-\log z-\log(1-\sigma)+O(z)$. With the same normalization, these expressions reproduce the tensor-type Love numbers of RN black hole found in \cite{Pereniguez2022,Charalambous2024,Xia2026}.

\section{Analytic Scalar-Type Love Matrix of RN Black Holes}

 Unlike the tensor sector, the scalar sector involves coupled gravitational and electromagnetic perturbations. In our previous work \cite{Xia2026},  we diagonalized the scalar-type perturbation equations to obtain a pair of
master equations, which we solved numerically. Here, we circumvent this difficulty by exploiting the
Harrison transformation. We first construct the horizon-regular scalar-type perturbations of the neutral seed
analytically in the Regge–Wheeler gauge and subsequently map them to the corresponding perturbations of
RN black holes. This approach enables us to determine the scalar-type Love matrix for $\ell\geq2$, including the mixed
gravitational and electromagnetic responses, in closed form for generic multipoles.

\subsection{Scalar-Type Love matrix of the Neutral Seed}
In the Schwarzschild--Tangherlini solution, the background Maxwell field vanishes, so the gravitational and electromagnetic perturbations decouple from each other. The effective Lagrangian densities for the static scalar-type perturbations are
\bea
\frac{\mathcal L_{\mathrm{grav}}}{\rho^{n+1}}
&=&\frac{(n+1)f}{2\rho}\bigl((H_2-K)H_0'-nH_2K'\bigr)
    +\frac{(n+1)f}{4}K'(nK'-2H_0')
\cr
&&+\frac{n(n+1)}{4\rho^2}\bigl(H_2^2-2H_2K-(n-1)K^2\bigr)
    -\frac{(n+1)f'}{4}(H_0+H_2)K'
\cr
&&+\frac{\lambda}{\rho^2}
   \Bigg(\, \dfrac12(H_1-\mathcal H_0')^2+\dfrac{f'}{f}H_1\mathcal H_0
       +\dfrac{n}{\rho^2}\bigl(f\mathcal H_1^2-\dfrac{1-f}{f}\mathcal H_0^2\bigr)
\cr
&&+\mathcal H_1\Bigl(f\bigl(nK'-H_0'-\dfrac{nH_2-H_0}{\rho}\bigr)
       -\dfrac{f'}2(H_0+H_2)\Bigr)
\cr
&&-\dfrac12 H_0H_2+\dfrac n2(H_2-H_0)K+\dfrac{n(n-1)}4 K^2\,\Bigg)
\cr
&&+\frac{n\lambda(\lambda-n-1)}{4(n+1)}
   \Big(\, -fG'^2+\dfrac{4f}{\rho^2}\mathcal H_1G'+\dfrac{(n-1)\lambda}{(n+1)\rho^2}G^2
\cr
&&+\dfrac{2G}{\rho^2}\bigl(H_2-H_0+(n-1)K\bigr)\,
\Big)\,,
\label{tensor}
\\
\frac{\mathcal L_{\mathrm{em}}}{\rho^{n+1}}
&=&\frac12\Big(a_t'^2+\dfrac{\lambda}{\rho^2}
       \bigl(\dfrac{a_t^2}{f}-f(a_L'-a_\rho)^2\bigr)\Big)\,.
\label{scalar}
\eea
where primes denote derivatives with respect to $\rho$. Varying with respect to $H_1$ and $a_\r$ gives
\bea
\lambda H_1=0,\quad
\lambda f a_\r=0,\quad \lambda=\ell(\ell+n)\,.
\label{H1ar}
\eea
For $\ell\geq1$, these equations imply $H_1=a_\r=0$ outside the horizon. At $\ell=0$, although $\l=0$, as we discussed in Section 3,  $H_1=a_\r=0$ can be achieved by making a proper gauge choice.

The variation with respect to $G$ gives the angular trace-free constraint
\bea
 H_2-H_0+(n-1)K=0,\quad \ell\ge2\,.
 \label{G}
\eea
At $\ell=1$, although the above constraint does not follow from the equation of motion for $G$, the condition in Eq.~\eqref{G} can still be imposed by an appropriate choice of the residual gauge parameter $\xi_{S(\ell=1)}$. In what follows, we focus on the $\ell\ge 1$ sector and defer the discussion of the monopole perturbations to Appendix A. Henceforth, unless otherwise specified, primes denote derivatives with respect to $x$.

Using the same radial coordinate $x$ as in the tensor sector, varying ${\cal L}_{\rm grav}$ with respect to $H_2$ and $\mathcal H_1$ and using Eq.~\eqref{G} to eliminate $H_2$ gives
\begin{align}
&
0={}\partial_x\big(H_0+(1+2x)(nK-H_0)\big)-\frac{2\lambda}{n(n+1)}(nK-H_0)\,,
\label{H2}\\
&
0={}(n+1)H_0-(n-1)(1+2x)(nK-H_0)-2nx(1+x)\partial_x(nK-H_0)\label{Hc2}\,.
\end{align}
 We define $W=nK-H_0$ and replace $K$ by $W$ in 
Eqs.~\eqref{H2} and \eqref{Hc2} to arrive at 
\begin{align}
&(1+2 x) W'(x)+H_0'(x)+\frac{2[n(n+1)-\lambda]}{n(n+1)} W(x)=0\,,
\label{1}\\
&2nx(1+x)W'(x)+(n-1)(1+2x)W(x)=(n+1)H_0(x)\,.
\label{2}
\end{align}
We further introduce $S=H_0+(1+2x)W$ and the effective multipole index $\tl=\ell/n$. Then Eq.~(\ref{1}) can be rewritten as 
\bea
W(x)=p S'(x),\quad H_0=S-p(1+2x) S'(x),\quad p=\frac{n+1}{2n\tl(\tl+1)}\,.
\label{H0}
\eea
Substituting the above expressions into Eq.~\eqref{2} yields the hypergeometric equation for $S(x)$
\bea
x(1+x)S''(x)+(1+2x)S'(x)-\tl(\tl+1)S(x)=0\,.
\label{Sfun}
\eea
Normalizing the horizon-regular solution  by $S(0)=1$, we have
\bea
S(x)={}_2F_1(\tl+1,-\tl;1;-x)\,.
\label{Hyp}
\eea
This is the same as the solution to $h_T(x)$ in Eq.~\eqref{Hypht} characterizing the static tensor perturbation. The remaining nonvanishing metric perturbations, $K$ and $H_2$, are determined by
\be
K(x)=\frac{S(x)-2p x S'(x)}{n} ,\quad H_2(x)=H_0(x)-(n-1)K(x)\,.
\label{K0}
\ee
In summary, the nonvanishing metric perturbations are given by
\bea
\begin{aligned}
H_0&={}_2F_1(-\tl,\tl+1;1;-x)
-\frac{(n+1)(1+2x)}{2n}{}_2F_1(1-\tl,\tl+2;2;-x)\,,
\\
K&=\frac{{}_2F_1(-\tl,\tl+1;1;-x)}{n}
-\frac{(n+1)x}{n^2}{}_2F_1(1-\tl,\tl+2;2;-x)\,,
\\
H_2&=\frac{{}_2F_1(-\tl,\tl+1;1;-x)}{n}
-\frac{(n+1)(n+2x)}{2n^2}{}_2F_1(1-\tl,\tl+2;2;-x)\,.
\end{aligned}
\label{grseed}
\eea
Varying ${\cal L}_{\rm em}$ gives the static Maxwell equation
in the background of Schwarzschild–Tangherlini black holes
\be
 x(1+x)a_t''(x)+2x a_t'(x)-\tl(\tl+1)a_t=0\,.
\ee
The horizon-regular electric solution may be expressed using the same function $S$:
\be
a_t=\k\,x{}_2\,F_1(\tl+2,1-\tl;2;-x)=\frac{\k\,x\, S'(x)}{\tl(\tl+1)}\,.
\label{at}
\ee
Remarkably, all the static perturbations considered here can be expressed in terms of the same hypergeometric function $S(x)$ and its derivative. Consequently, the tensor-type, gravitational scalar-type,
and electric scalar-type Love numbers of Schwarzschild–Tangherlini black holes are all governed by the connection coefficients of a single hypergeometric equation. Their common pattern of vanishing Love numbers and logarithmic responses can thus be traced to the same underlying mathematical structure. Similar to the tensor sector, the scalar-type Love number depends on whether $2\tl+1$ is integer valued or not. We thus distinguish two cases: 
\begin{enumerate}
\item For $2\tl+1\notin\mathbb Z$, the two branches of $S(x)$ have distinct series expansions when $x\gg1$,
\bea
S(x)=x^{\tl}\bigl[T+O(x^{-1})\bigr]
+x^{-\tl-1}\bigl[B+O(x^{-1})\bigr]\,,
\label{S}
\eea
where $S(0)=1$ fixes
$T=\Gamma(2\tl+1)/\Gamma(\tl+1)^2$ and
$B=\Gamma(-2\tl-1)/\Gamma(-\tl)^2$, yielding Eq.~\eqref{k0}, {\it i.e.}, $k_0=B/T$.
For $H_0$ and $a_t$, note that   acting $x\partial_x$ on Eq.~\eqref{S} brings down extra factors of $\tl$ and $-(\tl+1)$
to the leading tidal and response terms
respectively. Using this fact,  from Eq.~\eqref{H0} and Eq.~\eqref{at}, we read off response-to-tidal ratios in the large $x$ expansions of $H_0$ and $a_t$ as 
\bea
k_g:=\frac{B_{H_0}}{T_{H_0}}
=\g_\ell\frac{\tl+1}{\tl}\,k_0,
\qquad k_e:=\frac{B_{a_t}}{T_{a_t}}
=-\frac{\tl+1}{\tl}\,k_0\,.
\label{kge}
\eea
where $\g_\ell=(\ell+n+1)/(\ell-1)$. Note that $\g_\ell$ diverges at  $\ell=1$, reflecting the fact that the leading gravitational tidal source vanishes identically in this case. This is consistent with the well-known fact that gravitational scalar-type dipole perturbations of Schwarzschild–Tangherlini black holes correspond to a displacement of the center of
mass and can be removed by a coordinate transformation \cite{Hui2021, Martel2005, Regge1957}. The $2\times 2$ Love matrix constructed below therefore applies to generic multipoles with $\ell\ge2$.

For later convenience, we group $(H_0,\,a_t)$ into a vector $\mathbf u_0$, whose large-$x$ expansion gives
\bea
\mathbf u_0
\equiv\bigl(H_0^S,\,a_t^S\bigr)^{\mathrm T}
=x^{\tl}\bigl[\mathbf T_0+O(x^{-1})\bigr]
+x^{-\tl-1}\bigl[\mathbf B_0+O(x^{-1})\bigr]\,,
\label{u0}
\eea
where $\mathbf T_0=(T_{H_0},\,T_{a_t})^{\mathrm T}$ denotes the tidal source vector, $\mathbf B_0=(B_{H_0},\,B_{a_t})^{\mathrm T}$ denotes the response vector and the subscript $``0"$ denotes the neutral seed.  The gravitational and electric Love numbers can be assembled into a Love matrix $\mathbf L_0$ which is diagonal in this case:
\be
\mathbf B_0=\mathbf L_0\mathbf T_0,
\qquad
\mathbf L_0=\frac{\tl+1}{\tl}\,k_0
\begin{pmatrix}\g_\ell&0\\0&-1\end{pmatrix}\,.
\label{diagk0}
\ee

\item For $2\tl+1\in\mathbb Z$, there are two cases.  At integer $\tl$, the regular $S(x)$ is a polynomial, and thus $H_0$ and $a_t$ have zero response terms. At half-integer $\tl$, we use the  expansion in Eq.~\eqref{Slog} with a logarithmic term and obtain 
\be
\mathbf B_0
=\frac{\tl+1}{\tl}\,R
\begin{pmatrix}\g_\ell&0\\0&-1\end{pmatrix}\mathbf T_0\,.
\ee
\end{enumerate}
We extract the scalar-type Love numbers of the neutral seed from the tidal and response terms in $H_0$ and $a_t$. These terms dominate the large-distance expansions of the electric part of the Weyl tensor and electric field. Ref.~\cite{Hui2021} uses the same set of fields to match the gravitational and electric tidal Wilson coefficients in the worldline EFT.
To compare with their results, we note that Eq.~\eqref{RWtoH} implies $a_t$ is identical in the two gauges and our $H_0$ differs from theirs by $nK^{\rm RW}/(2x)$, whose contribution to the tidal and response terms is one power lower than the leading term. Thus, the tidal and response terms in $H_0$ and $a_t$ are the same in both our and their gauges.  Using their Eqs.~(3.19) and (4.77), we obtain
\bea
k_S^{\mathrm{H}}=-\frac{\tl+1}{\tl}k_e,\qquad
k_Z^{\mathrm{H}}=\gamma_\ell\frac{\tl+1}{\tl}k_g\,,
\nonumber
\eea
which reproduces the spin-1 scalar-mode Love number given in \cite[Eq.~(4.32)]{Hui2021} and the spin-2 Zerilli mode Love number given in \cite[Eq.~(4.70)]{Hui2021}. When the response contains a logarithmic term, the Love number is determined from the coefficient of $\log x$. The factors above also convert our logarithmic Love numbers to those of \cite{Hui2021}.

\subsection{Scalar-Type Love matrix of RN black holes}
We recall that in the RW gauge, the perturbations are expressed as
\be
\delta g_{tt}=\bar V^2 H_0Y_{\ell m},\quad
\delta A_t=a_tY_{\ell m},\quad
\delta g_{xx}=\bar g_{xx}H_2Y_{\ell m},\quad
\delta g_{AB}=\bar g_{AB}K Y_{\ell m}\,.
\ee
On the other hand, comparing to the $\sigma$-model variables $ g_{tt}=- V^2$, $ \g_{ij}= V^{2/n} g_{ij}$, and $ A=\k\hP\,dt$, we see that $H_0$ and $a_t$ correspond to perturbations of the $\sigma$-model variables $\bar V$ and $\hP$ as
\be
\delta V=-\frac{\bar V}{2}H_0Y_{\ell m},\qquad
\delta\hP=\frac{a_t}{\k}Y_{\ell m}\,.
\ee
 Thus we can use $H_0$ and $a_t$ as the basic variables in the linearized Harrison transformation. Consequently, the Harrison transformation acting on $(H_0,a_t)$  can be written as 
\bea
\begin{pmatrix}H_0^{RN}\\a_t^{RN}\end{pmatrix}
=\mathbf M\begin{pmatrix}H_0^{S}\\a_t^{S}\end{pmatrix}=\begin{pmatrix}
\dfrac{1+\sigma \bar V_S^2}{1-\sigma \bar V_S^2}\,
& \dfrac{4\sqrt{\sigma}}{\kappa(1-\sigma \bar V_S^2)}\\[0.6em]
\dfrac{\kappa\sqrt{\sigma}}{1-\sigma}\,\bar V_{RN}^{2}\,
& \dfrac{(1-\sigma)(1+\sigma \bar V_S^2)}{(1-\sigma \bar V_S^2)^2}
\end{pmatrix}\begin{pmatrix}H_0^{S}\\a_t^{S}\end{pmatrix}\,.
\label{inf}
\eea
Here  we use the background relation $\bar V_{RN}=(1-\sigma)\bar V_S/(1-\sigma\bar V_S^2)$. At infinity, the matrix  reduces to  
\bea
\mathbf M_\infty=\frac{1}{1-\sigma}
\begin{pmatrix}
1+\sigma\, & 4\sqrt{\sigma}/\kappa\\
\kappa\sqrt{\sigma}\, & 1+\sigma
\end{pmatrix}\,.
\label{Minf}
\eea
Varying $\bar \gamma_{ij}=\bar V^{2/n}\bar g_{ij}$ gives
\bea
\delta\gamma_{ij}=\bar V^{2/n}\delta g_{ij}
+\frac{2}{n}\frac{\delta V}{\bar V}\bar\gamma_{ij}.
\eea
The radial and angular amplitudes are
\bea
\frac{\delta\gamma_{xx}}{\bar\gamma_{xx}}=
\left(H_2-\frac{H_0}{n}\right)Y_{\ell m},\qquad
\delta\gamma_{AB}=\bar\gamma_{AB}\left(K-\frac{H_0}{n}\right)Y_{\ell m}.
\eea
The Harrison map preserves $\bar\gamma_{ij}$ and its perturbation $\delta\gamma_{ij}$ at the same $x$. Consequently, the two fractional amplitudes on the right are equal on the seed and RN sides. Solving these equalities for the RN metric amplitudes
gives
\be
H_2^{RN}=\frac{H_0^{RN}}{n}+\left(H_2^S-\frac{H_0^S}{n}\right),\quad
K^{RN}=\frac{H_0^{RN}}{n}+\left(K^S-\frac{H_0^S}{n}\right)\,.
\label{K}
\ee
Equations \eqref{inf} and \eqref{K}, together with the analytic seed solutions \eqref{grseed} and \eqref{at}, completely determine the static scalar-type perturbations of RN black holes. However, extracting the corresponding
Love matrix does not require the full radial dependence of these perturbations. Instead, as we shall
demonstrate, the asymptotic matrix $M\infty$ is sufficient to relate the tidal and response coefficients of the
charged solution to those of the neutral seed. We distinguish two cases according to whether $2\tl+1$ is
an integer.
\begin{enumerate}
\item For $2\tl+1\notin\mathbb Z$, write the charged RW fields as
\bea
\mathbf u_{RN}=\bigl(H_0^{\mathrm{RN}},\,a_t^{\mathrm{RN}}\bigr)^{\mathbf T}
=x^{\tl}\bigl[\mathbf T+O(x^{-1})\bigr]
+x^{-\tl-1}\bigl[\mathbf B+O(x^{-1})\bigr]\,,
\eea
where we have grouped the tidal sources and responses of $(H_0^{\mathrm{RN}},\,a_t^{\mathrm{RN}})$ into two vectors  ${\mathbf T}$ and ${\mathbf B}$.
The asymptotic limit of Harrison transformation Eq.~\eqref{inf} acts separately on the two branches:
\bea
\mathbf T=\mathbf M_\infty\,\mathbf T_0,\qquad
\mathbf B=\mathbf M_\infty\,\mathbf B_0,\label{RNTB}
\eea
Using $\mathbf B_0=\mathbf L_0\,\mathbf T_0$, we obtain
$\mathbf B=\mathbf{L}_{\rm RN}\,\mathbf T$, with
$\mathbf{L}_{\rm RN}=\mathbf M_\infty\,\mathbf L_0\,\mathbf M_\infty^{-1}$:
\bea
\mathbf{L}_{\rm RN}=
\frac{k_0}{(1-\sigma)^2}\frac{\tl+1}{\tl}
\begin{pmatrix}
\gamma_\ell(1+\sigma)^2+4\sigma
&-\dfrac{4}{\kappa}(\gamma_\ell+1)\sqrt{\sigma}(1+\sigma)\\[4pt]
\kappa(\gamma_\ell+1)\sqrt{\sigma}(1+\sigma)
&-(1+\sigma)^2-4\sigma\gamma_\ell
\end{pmatrix}.
\label{lovematrix}
\eea
Rows label responses and columns label tidal sources, both in the order $(H_0,a_t)$.

\item For $2\tl+1\in\mathbb{Z}$. At integer $\tl$, the terminating seed series gives zero
response. At half-integer $\tl$, the Love matrix is defined using the coefficient in front of the logarithmic term. Since the Harrison transformation ${\mathbf M}_\infty$ remains the same, we find in this case, the Love matrix is obtained from Eq.~\eqref{lovematrix} by replacing $k_0$ by $R$, with $R$ given in Eq.~\eqref{R}.
\end{enumerate}

\subsection{Comparison with previous numerical results}

To compare with the numerical results given in \cite{Xia2026}, we need to first 
express the master functions $\Psi_S,\,\Psi_Z$ defined in \cite[Eq. (85)]{Xia2026} in terms of the variables defined here in RW gauge.  Recall that in \cite[Eq. (85)]{Xia2026}
\be
\frac{\Psi_S}{r^{(n+1)/2}}=\frac{1}{\sqrt{\lambda}}rP_{\mathrm{aux}},
\qquad
\frac{\Psi_Z}{r^{(n+1)/2}}=\frac{2\sqrt{\lambda(n+1)\mathcal F}}{\mathcal G}\frac{f\mathcal V}{r}\,,
\ee
where $P_{\mathrm{aux}}$ and ${\cal V}$ are originally defined in a different gauge adopted by \cite{Hui2021}. ${\cal F}$ and ${\cal G}$ depend on the profile of the background fields
\be
\begin{aligned}
\mathcal F&=-2(n+1)rf'-2n(n+1)f+n(2\lambda+r^2\psi'^2)\,,
\\
\mathcal G&=(n+1)rf'-2(n+1)f+2\lambda\,.
\end{aligned}
\ee

Utilizing Eq.~\eqref{RWtoH} in \cite[Eqs. (80, 83)]{Xia2026},  we reexpress $P_{\mathrm{aux}}$ and $\mathcal V$ in terms of the variables $H_0$, $H_2$, $K$, and $a_t$ defined in RW gauge as 
\bea
\begin{aligned}
&r P_{\mathrm{aux}}=-r\,a_t' +r\,\frac{\psi'}{2}(H_2-H_0)+\frac{r^2\psi''}{2}K\,,
\label{Paux}
\\
&\frac{f\mathcal V}{r}=-\frac{K}{2}-\frac{(n+1)}{2\lambda}\left(f\bigl(H_2-(rK)'\bigr)+\frac{rf'}{2}K\right).\label{fV}
\end{aligned}
\eea

Using the fact that near infinity, the dominant terms in $rP_{\mathrm{aux}}$ and $f\mathcal V/r$ are  $-ra_t'$ and $-\frac{K}{2}-\frac{(n+1)}{2\lambda}f\bigl(H_2-(rK)'\bigr)$ respectively, we read off the Love numbers defined for master functions $(\Psi_S,\,\Psi_Z)$ as follows:
\begin{itemize}
    \item For $2\tl+1\notin \mathbb{Z}$, each master field admits two independent series expansions in $x$:
\bea
\mathbf \Psi=\frac{(\Psi_S,\,\Psi_Z)^{\mathrm T}}{r^{(n+1)/2}}=x^{\tl}\bigl[\mathbf T_\Psi+O(x^{-1})\bigr]
+x^{-\tl-1}\bigl[\mathbf B_\Psi+O(x^{-1})\bigr]\,.
\nonumber
\eea
where for convenience of presentation, the sources and responses of the two master fields are grouped into two vectors $\mathbf T_\Psi=(T_S,\,T_Z)^{\mathrm T},\mathbf B_\Psi=(B_S,\,B_Z)^{\mathrm T}$. In terms of the source and response vectors $\mathbf T$ and $\mathbf B$  of $H_0$ and $a_t$ introduced in Eq.~\eqref{RNTB}, we deduce
\bea
\mathbf T_\Psi
=\mathbf C_T\mathbf T,
\qquad
\mathbf B_\Psi
=\mathbf C_B\mathbf B\,.
\nonumber
\eea
where the conversion matrices $\mathbf C_T$ and $\mathbf C_B$ are
\bea
\begin{aligned}
\mathbf C_T&=
\begin{pmatrix}
0 & -\ell/\sqrt{\lambda}\\[3pt]
-\alpha(\ell-1)/(\ell+n) & 0
\end{pmatrix},&
\mathbf C_B&=
\begin{pmatrix}
0 & (\ell+n)/\sqrt{\lambda}\\[3pt]
-\alpha(\ell+n+1)/\ell & 0
\end{pmatrix},
\end{aligned}
\eea

where $\alpha=\sqrt{\lambda(n+1)/(2n(\lambda-n-1))}$.
Since $x=(z^{-1}-1)/(1-\sigma)$ and at large $x$, $x\sim 1/(z(1-\s))$, 
the source and response vectors in $z$-coordinate become
$\mathbf T_\Psi^{(z)}=(1-\sigma)^{-\tl}\mathbf T_\Psi$ and
$\mathbf B_\Psi^{(z)}=(1-\sigma)^{\tl+1}\mathbf B_\Psi$.  
Defining Love matrix in the $z$-coordinate as $\mathbf B_\Psi^{(z)}=\mathbf L^{(z)}\,\mathbf T_\Psi^{(z)}$,  we thus have
\bea
\mathbf L^{(z)}
=(1-\sigma)^{2\tl+1}\,
\mathbf C_B\,\mathbf L_{\rm RN}\,\mathbf C_T^{-1}\,.
\eea
Substitution of Eq.~\eqref{lovematrix} gives rise to
\bea
\mathbf L^{(z)}
=k_0\,(1-\sigma)^{2\tl-1}\left(\frac{\tl+1}{\tl}\right)^2
\begin{pmatrix}
(1+\sigma)^2+4\sigma\gamma_\ell
&-2(\gamma_\ell+1)\sqrt{\sigma\gamma_\ell}(1+\sigma)\\[3pt]
-2(\gamma_\ell+1)\sqrt{\sigma\gamma_\ell}(1+\sigma)
&\gamma_\ell\bigl(\gamma_\ell(1+\sigma)^2+4\sigma\bigr)
\end{pmatrix}.
\label{psilove}
\eea

\item For $2\tl+1\in \mathbb{Z}$, at integer $\tl$ the response vector vanishes. At half-integer
$\tl$, the unambiguous Love number is defined using the coefficient in front of the logarithmic term. Repeating the analysis of the previous subsection, we find that the Love matrix is of the same form as Eq.~\eqref{psilove} with $k_0$ replaced by $-R$, where $R$ is given in Eq.~\eqref{R}.
\end{itemize}

We are now ready to compare the analytic results above to the numerical ones obtained in \cite{Xia2026}. 
For a solution with both tidal sources $(T_S^{(z)},T_Z^{(z)})$ present, Eq.~\eqref{psilove} gives
\be
\frac{B_Z^{(z)}}{T_Z^{(z)}}
=\mathbf L_{ZZ}^{(z)}
 +\mathbf L_{ZS}^{(z)}\frac{T_S^{(z)}}{T_Z^{(z)}},\qquad \frac{B_S^{(z)}}{T_S^{(z)}}
=\mathbf L_{SS}^{(z)}
 +\mathbf L_{SZ}^{(z)}\frac{T_Z^{(z)}}{T_S^{(z)}}\,.
\ee
The term $\mathbf L_{ZZ}^{(z)}T_Z^{(z)}$ describes the gravitational response to an external gravitational tidal field, whereas $\mathbf L_{ZS}^{(z)}T_S^{(z)}$
describes the gravitational response induced by an external electric tidal field. In \cite{Xia2026} the purely gravitational Love number $k_Z$ is defined in the absence of an electric tidal source, yielding $k_Z=\mathbf L_{ZZ}^{(z)}$. Similarly, the purely electric Love number $k_S$ is defined in the absence of a gravitational tidal source, yielding $k_S=\mathbf L_{SS}^{(z)}$. We plot these coefficients against
the charge-to-mass ratio $e=q/\mu$, which is related to $\s$ as
\be
\sigma=\frac{1-\sqrt{1-e^2}}{1+\sqrt{1-e^2}}\,.
\ee

\begin{figure}
\centering
\includegraphics[width=\linewidth]{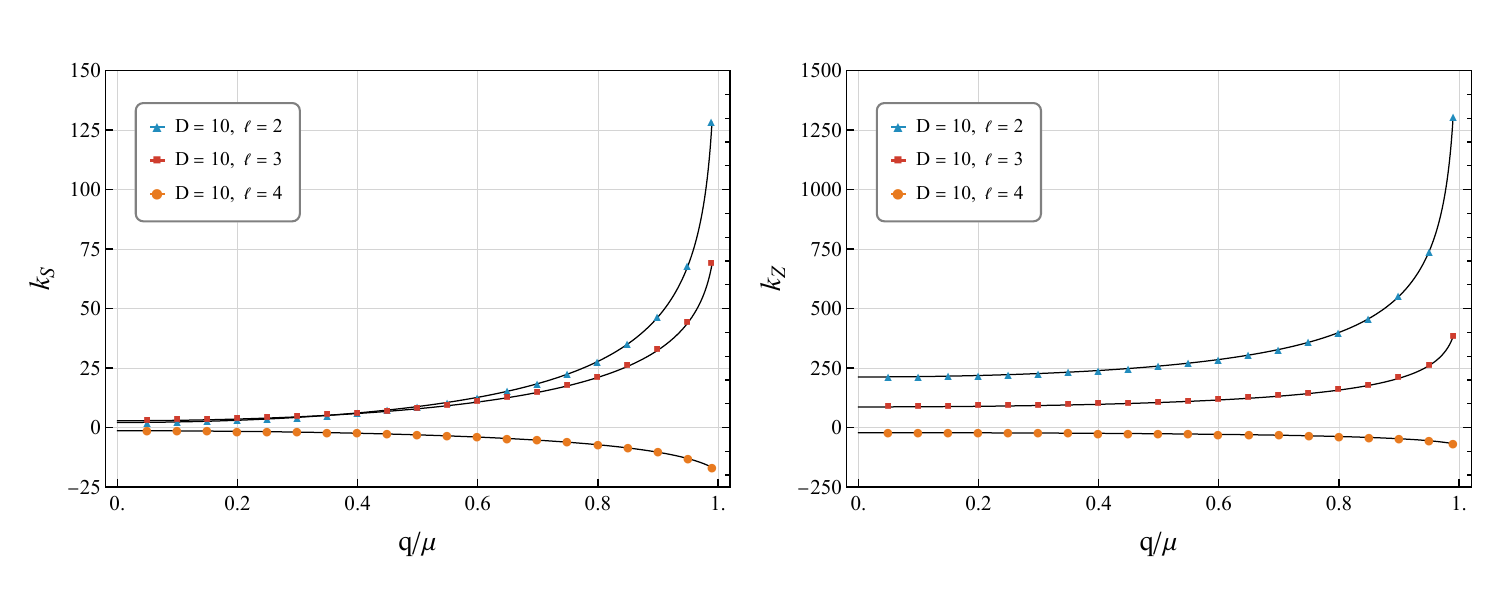}
\caption{Comparison between analytic results (solid curves) and numerical shooting points for $k_S$ and
$k_Z$ at $D=10$ and $\ell=2,3,4$ corresponding to $2\tilde{\ell}+1\notin\mathbb{Z}$.}
\label{D10}
\end{figure}

\begin{figure}
\centering
\includegraphics[width=\linewidth]{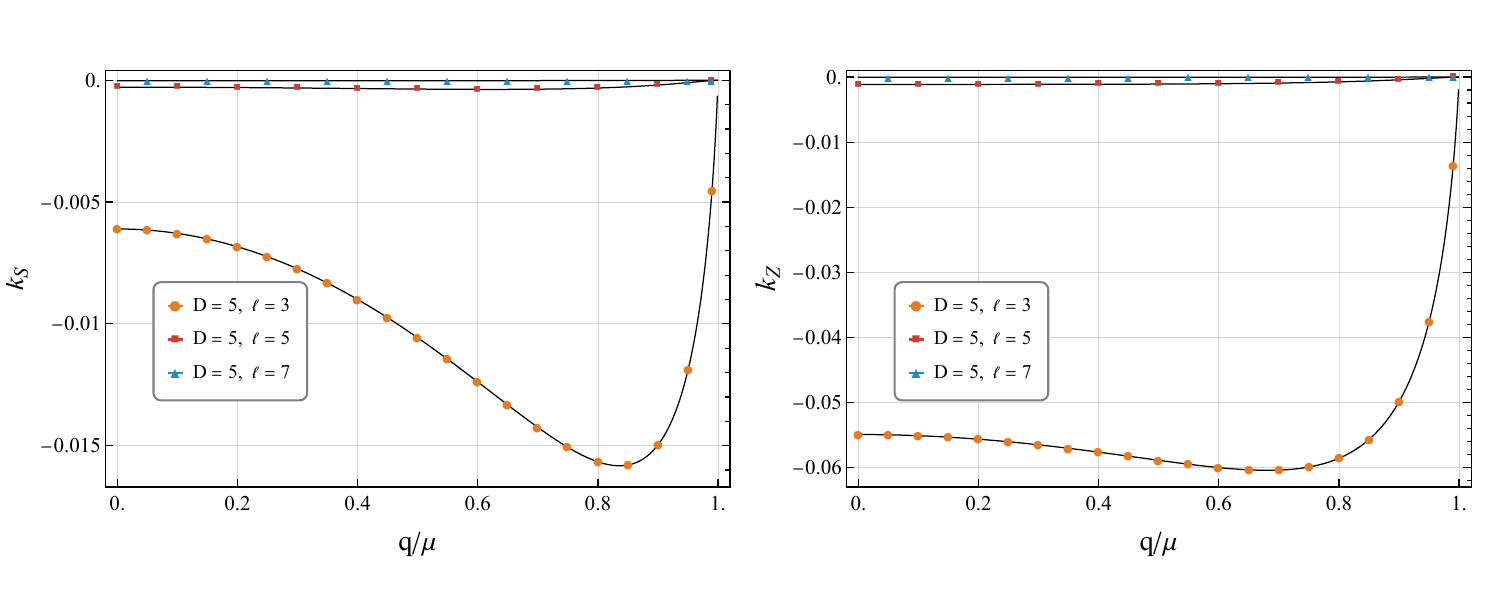}
\caption{Comparison between analytic results (solid curves) and numerical points for the logarithmic Love numbers $k_S$ and $k_Z$ obtained from case-by-case asymptotic expansions at $D=5$ and
$\ell=3,5,7$, corresponding to $2\tilde{\ell}+1\in\mathbb{Z}$.}
\label{D5}
\end{figure}

Figures~\ref{D10} and \ref{D5} exhibit several examples in which
$2\tilde\ell+1$ can be noninteger or integer. 
In Fig.~\ref{D10}, the numerical Love numbers are obtained by integrating the master equations of
Ref.~\cite{Xia2026} from the horizon at $z = 1$ toward spatial infinity at $z = 0$, imposing regularity at the horizon
and fitting the numerical solutions to the asymptotic growing and decaying modes. In Fig.~\ref{D5}, the
logarithmic response coefficients are extracted by substituting asymptotic series expansions into the
RN perturbation equations of Ref.~\cite{Xia2026} on a case-by-case basis. The spacetime dimensions and multipole indices coincide with those considered in Figs.~7 and~6 of Ref.~\cite{Xia2026}, respectively. In both cases,
our analytic results exhibit excellent agreement with the previous calculations over the entire range of charge-to-mass ratios considered. 

\section{Conclusions and Discussions}

In this work, we have investigated the static tidal response of higher-dimensional Reissner–Nordström black holes by exploiting the $SL(2,\mathbb{R})$ symmetry emerging from the timelike reduction of Einstein–Maxwell theory. Linearizing the
Harrison transformation establishes an exact map between static tensor- and scalar-type perturbations of Schwarzschild–Tangherlini and Reissner–Nordström black holes. This approach circumvents the complexity of the coupled gravitational and electromagnetic perturbation equations and allows their solutions to be expressed in terms of hypergeometric functions.

Our main result is that, in an appropriately chosen perturbation basis and radial coordinate, the scalar-type Love matrices of neutral and charged black holes are related by a similarity transformation. This relation enables us to determine the scalar-type Love matrix of RN black holes for generic multipoles, including the mixed gravitational and electromagnetic responses, algebraically from that of the neutral seed. It also provides a symmetry-based explanation for their common pattern of vanishing Love numbers and logarithmic responses. Our analytic results reproduce the known tensor-type Love numbers and exhibit excellent agreement with previous calculations in the scalar sector.

More generally, our findings demonstrate the utility of solution-generating symmetries in uncovering the underlying structure of black hole tidal responses. The present construction is restricted to nonextremal black holes and perturbations compatible with a static, purely electric ansatz. It would be interesting to explore whether analogous methods can be extended to vector-type perturbations, rotating black holes, and charged black holes in theories with richer duality symmetries.

Another natural extension of our work is to investigate the tidal response of extremal RN black holes \cite{Pereniguez2022,Kehagias2024,Noumi2026}. The analytic expressions obtained in this work allow us to directly examine the near-extremal behavior of the tensor-type Love numbers and scalar-type Love matrices by taking the limit $\sigma\to1$ \cite{Pereniguez2026}. However, owing to the degenerate nature of the extremal horizon, it remains unclear whether the static tidal response of a strictly extremal black hole coincides with the limiting response of its nonextremal counterpart \cite{Saskowski2025}. Interestingly, the spatial metric of the dimensionally reduced theory becomes flat in the extremal case, potentially offering a simpler route to solving the perturbation equations directly and analytically. We leave a detailed investigation of these issues for future work.

{\bf Note added:} The Mathematica notebooks accompanying this paper, which can be used to reproduce and verify our results, are publicly available in the GitHub repository \cite{MathematicaCode}.

\section*{Acknowledgements}
We acknowledge the use of ChatGPT and Claude during the exploratory and editorial stages of this
work. All technical results were independently verified by the authors. M.X. and Y.P. are supported
by the National Natural Science Foundation of China (NSFC) under Grants No. 12575076 and No.
12247103.

\appendix
\section{Static Scalar-Type Monopole Perturbations }
At $\ell=0$, since $Y_{00}$ is constant, modes associated with $\mathcal H_0$, $\mathcal H_1$, $G$ and $a_L$ are absent. Using Eq.~\eqref{shifts} at $\ell=0$, we build the following gauge-invariant perturbations
\bea
\hat H_0=H_0+\frac{\rho f'}{2f}K,\qquad
\hat a_t=a_t-\frac{\rho\psi'}{2}K\,.
\eea
For the \st, primes above denote derivatives with respect to  $\rho$. In the gauge $K=0$, obtained by setting $\xi_1=-\rho K/2$, $\hat H_0=H_0$ and $\hat a_t=a_t$. Furthermore, as $\psi=0$, by choosing the residual gauge parameters $\xi'_0=-H_1/f$ and $\chi'=-a_\rho$, one can set $H_1=a_\rho=0$ while leaving these invariants unchanged. In terms of the new radial coordinate $x=(\rho^n-m)/m$, the effective Lagrangian densities Eq.~\eqref{tensor} and Eq.~\eqref{scalar} at $\ell=0$ reduce to
\be
\mathcal L_{\ell=0}
=\frac{m(n+1)}{4}\bigl(2xH_2 H_0'+H_2^2\bigr)
 +\frac{mn}{2}(1+x)^2(a_t')^2 \,,
\ee
where we have substituted $f=x/(1+x)$ and 
primes now denote derivatives with respect to $x$. The field equations for $H_0$, $H_2$ and $a_t$ take the simple forms
\bea
(xH_2)'=0,\qquad H_2+xH_0'=0,\qquad
\big((1+x)^2a_t'\big)'=0\,.
\eea
These equations can be integrated to yield
\be
H_0=C_0+\frac{C_m}{x},\qquad H_2=\frac{C_m}{x},\qquad
a_t=C_e+\frac{C_q}{1+x}\,,
\label{l0sol}
\ee
where $C_0,\, C_m,\,C_e,\,C_q$ are integration constants. At infinity $g_{tt}\to-1+C_0$ and $a_t\to C_e$. We can set $C_0=0$ by rescaling time, and set $C_e=0$ by performing a residual U(1) gauge transformation generated by $\Lambda=-C_e t$. The constants $C_m$ and $C_q$ represent changes in mass and charge parameters of the background solution. Specifically, expanding around the neutral black hole, up to first order in the mass and charge variation, we have 
\be
\delta g_{tt}=\frac{\delta m}{m(1+x)},\quad \delta A_t=\kappa\frac{\delta q}{m(1+x)}\,.
\ee
Comparing the expressions with $fH_0$ and $a_t$ obtained in Eq.~\eqref{l0sol}, we find
\be
C_m=\frac{\delta m}{m},\qquad C_q=\frac{\kappa\,\delta q}{m}.
\ee

Thus, the static monopole perturbations of the neutral seed correspond to infinitesimal variations of
the mass and electric charge, together with removable gauge modes.

\end{document}